%% file: main.tex
\documentclass[
    aps,
    pre,
    11pt,
    onecolumn,
    notitlepage,
    nofootinbib
]{revtex4-2}

\usepackage{graphicx}
\usepackage{amsmath,amssymb}
\usepackage{hyperref}
\usepackage{algorithm}
\usepackage{algpseudocode}
\usepackage{xcolor}
\usepackage[rightcaption]{sidecap}
\usepackage{wrapfig}
\usepackage{comment}
\usepackage[normalem]{ulem}
\usepackage{tikz}
\usetikzlibrary{matrix, positioning, arrows.meta, calc}
\usepackage{amsmath}
\makeatletter
\newcounter{algorithm@type}
\makeatother

\begin{document}

\title{WEST: an ergodic algorithm for randomizing weighted networks with fixed strength sequences}

\author{Giuseppe Glaviano}
\author{Salvatore Miccichè}
\affiliation{Dipartimento di Fisica e Chimica - Emilio Segrè, Università degli Studi di Palermo, Viale delle Scienze, Ed. 18, 90128, Palermo, Italy}

\begin{abstract}
    In network science, null models are essential for assessing the statistical significance of specific characteristics of real-world networks. A fundamental constraint for null models of weighted networks is the preservation of the strength sequence. Nevertheless, existing algorithms that impose the strength sequence as a hard constraint have fundamental limitations, such as violations of ergodicity that lead to biased sampling, or long mixing times. In this paper, we present WEST (Weighted Strength Transfer), an algorithm for randomizing weighted networks with integer- or real-valued weights. We formally prove that the algorithm generates an ergodic Markov chain and, by employing the Metropolis-Hastings algorithm, we enforce a uniform stationary distribution. This results in an algorithm capable of performing unbiased sampling of graphs with a fixed strength sequence. Finally, we provide empirical tests showing that WEST has a substantially lower mixing time than the Ansmann-Lehnertz algorithm.
\end{abstract}

\maketitle
\section{Introduction}
In network science, null models are essential tools for understanding the structural properties of complex networks. They provide a baseline against which the observed features of a network can be compared, allowing the detection of significant patterns and deviations from randomness. The basic idea is to compare a real-world network with a null model that preserves some of the properties of the original network while randomizing others. The first approaches to this problem were microcanonical models that randomized the topology of one-mode networks while exactly preserving the degree sequence of the original graph, using edge-swap procedures \cite{maslov2002specificity, maslov2004detection}. In 2014, the Curveball algorithm was proposed to randomize binary bipartite networks while preserving their degree sequences \cite{strona2014fast}. This represented a turning point for microcanonical models of binary networks, as it introduced a procedure capable of swapping multiple edges within a single iteration, thereby making the randomization process more efficient. The algorithm was subsequently improved in terms of computational efficiency \cite{godard2022fastball} and generalized to binary one-mode networks \cite{carstens2018unifying}. 

In parallel with microcanonical models, several canonical models were developed that relax the exact constraints, preserving the required properties only on average \cite{park2004statistical, cimini2019statistical}. Canonical models offer a major advantage in computational efficiency, but at the cost of allowing fluctuations in the constrained properties. This framework, based on the maximum entropy principle, has also been employed as a null model for network analysis, for example, to preserve the degree sequence \cite{squartini2011analytical}.

A null model that preserves only the degree sequence is insufficient for the study of weighted networks. Indeed, it neglects the information encoded in the edge weights. Alternatively, one can employ null models that preserve both the degree and strength sequences, such as the Enhanced Configuration Model (ECM) \cite{mastrandrea2014enhanced}, or models that preserve only the strength sequence, such as the Bipartite Weighted Configuration Model (BiWCM) \cite{bruno2023inferring}.  Null models based solely on strength preservation are known to produce dense networks in most cases, even when the original network is sparse. This is due to he spreading of weights across previously unconnected node pairs. Besides these potential flaws, such null models have nevertheless been employed in the statistical validation of weighted networks; see, for instance Ref. \cite{bruno2023inferring}.

In the microcanonical framework, two alternative approaches to the WCM and BiWCM have been proposed to sample weighted networks while exactly preserving both the degree and strength sequences of the nodes: the algorithm introduced by Zlatić et al. \cite{zlatic2009rich} and the one proposed by Ansmann and Lehnertz \cite{ansmann2011constrained}. Both methods have important limitations. The Zlatić algorithm generates a non-ergodic Markov chain with a non-symmetric transition matrix, resulting in a biased sampling of the graphs. Conversely, the Ansmann–Lehnertz algorithm can generate unbiased samples but was originally designed for the randomization of dense or complete networks. As a result, when applied to sparse networks, it becomes extremely inefficient in terms of mixing time. The goal of this paper is to propose a microcanonical alternative to the canonical WCM and BiWCM models, based on a revised version of the Zlatić algorithm, designed to overcome the limitations of previously proposed microcanonical approaches.

The paper is organized as follows. In Sections \ref{sec:zlatic} and \ref{sec:ansmann_algorithm}, we describe the algorithms proposed by Zlatić et al. and Ansmann and Lehnertz, respectively, and discuss their limitations in detail. 

In Section \ref{sec:west}, we introduce our new algorithm, \textit{WEST} (Weighted Strength Transfer), for randomizing weighted networks while preserving the strength sequence. 

In Section \ref{sec:mixing_time}, we estimate the mixing time of WEST using the methodology proposed by Neal \cite{neal2025stopping}, showing that it can be up to 100 times faster than the Ansmann-Lehnertz algorithm. 

Finally, in Section \ref{sec:ergodicity}, we provide a formal proof that the WEST algorithm generates an ergodic Markov chain.

\section{Existing Microcanonical Models for Weighted Networks}

Given a strength sequence, we can formally define a set $\mathcal{G}$ containing all graphs with that strength sequence. The goal of a microcanonical model is to start from a real-world network $G \in \mathcal{G}$ and randomize it to obtain another network $G^* \in \mathcal{G}$ sampled with probability $\frac{1}{|\mathcal{G}|}$. Microcanonical algorithms consist of a sequence of moves that introduce small, local modifications to the network, with each move designed to preserve the desired constraints while exploring the corresponding configuration space. After a certain number of steps, the algorithm stops and samples the current graph. Formally, this process can be described as a Markov Chain Monte Carlo (MCMC). To obtain an unbiased sample of graphs, the Markov chain must have a uniform stationary distribution \cite{glaviano2026unbiased, carstens2017switching}. This requires the underlying Markov chain to be ergodic and symmetric. Finally, the Markov chain must evolve for a sufficient number of steps to approach its stationary distribution. This timescale is commonly referred to as the \textit{mixing time}.

In this section, we recall two algorithms proposed for randomizing a network while preserving its strength sequence and analyze them as MCMC methods. We show that the algorithm proposed by Zlatić et al. \cite{zlatic2009rich} is not ergodic and does not have a symmetric transition matrix. For the Ansmann-Lehnertz algorithm \cite{ansmann2011constrained}, we show why it is extremely slow in terms of mixing time, especially for sparse graphs.

\subsection{Zlatić algorithm} \label{sec:zlatic}
In 2009, Zlatić et al. proposed an algorithm that generalizes the Maslov-Sneppen procedure to randomize weighted one-mode networks to study the rich-club coefficient. They observed that the classical Maslov-Sneppen algorithm, which consists of selecting two edges and swapping their endpoints, becomes inefficient as the network becomes denser. In fact, if the selected edges are $(a,b)$ and $(c,d)$, the swapping procedure removes the original edges and creates either the pairs $(a,d)$ and $(b,c)$ or $(a,c)$ and $(b,d)$. In a dense network, the newly created edges are likely to already exist. Since this would result in multi-edges, the proposed move is rejected. Consequently, as network density increases, the rejection rate can become very high, leading to an inefficient algorithm.

To overcome this limitation, Zlatić et al. proposed an algorithm that allows multi-edges, thereby generalizing the Maslov-Sneppen procedure to weighted networks while preserving the strength sequence. The algorithm works as follows:

\begin{enumerate}

    \item \textbf{Input.} The algorithm takes as input the adjacency matrix $A$ of the network, the edge list $E$, and the total number of iterations.

    \item \textbf{Identify the minimum edge weight.} The algorithm identifies $w_m$ as the minimum weight among all edges in the network.

    \item \textbf{Select the source edges.} The algorithm randomly selects two edges, $(a, b)$ and $(c, d)$, from the edge list $E$, which we will refer to as the \textit{source edges}. The weights of these edges are denoted by $w_{ab}$ and $w_{cd}$, respectively.

    \item \textbf{Determine the target edges.} To preserve the strength of each node, the endpoints of the two selected edges must be cross-wired. The algorithm therefore chooses uniformly at random between the two possible pairings, $\{(a,c),(b,d)\}$ and $\{(a,d),(b,c)\}$. Without loss of generality, in the following, we denote the selected target edges as $(a,k)$ and $(b,l)$.

    \item \textbf{Apply the weight transfer.} The algorithm transfers a weight of $w_m$ from the source edges to the target edges. Specifically, it decreases the weights of the source edges by $w_m$ and increases the weights of the target edges by $w_m$. If $A$ is the adjacency matrix, it will be updated as follows:
    
    \[
    \begin{aligned}
        A_{ab}' &= A_{ab} - w_m, \\
        A_{cd}' &= A_{cd} - w_m, \\
        A_{ak}' &= A_{ak} + w_m, \\
        A_{bl}' &= A_{bl} + w_m.
    \end{aligned}
    \]

    This operation preserves the strength of each node, as the total weight of the edges incident to each node remains unchanged. Since the graph is undirected, its adjacency matrix is symmetric, and therefore all the corresponding entries with swapped indices must also be updated. For example, $A_{a,b}' = A_{b,a}'$, and so on.

    \item \textbf{Update the edge list and $w_m$.} If the weight of a source edge becomes zero after the transfer, the edge is removed from the edge list $E$. Conversely, if a target edge did not previously exist in the network, it is added to the edge list $E$. Moreover, the algorithm updates $w_m$ to reflect the new minimum weight among all edges in the network.

    \item \textbf{Repeat.} The algorithm repeats the above steps for the specified number of iterations.

\end{enumerate}

\begin{figure}[ht]
    \centering
    \includegraphics[width=0.9\textwidth]{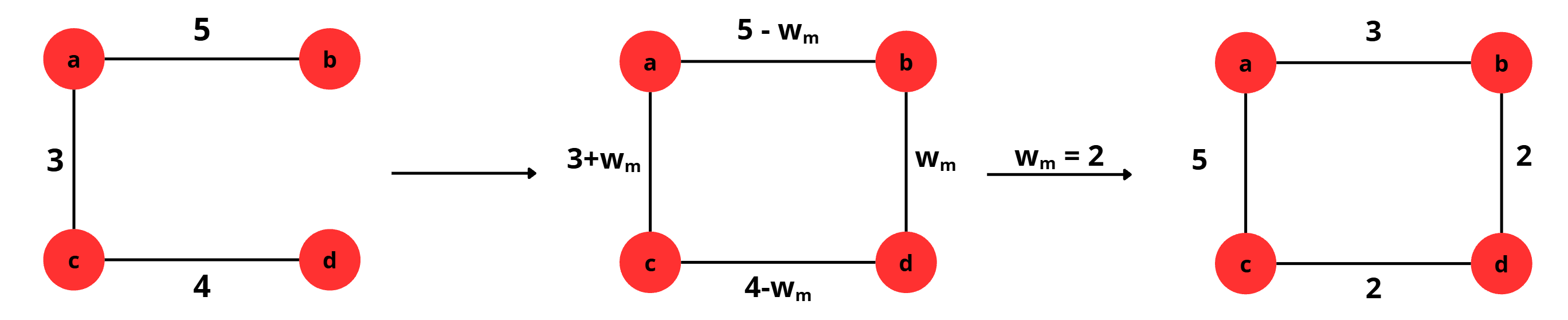}
    \caption{Example of the Zlatić weight transfer procedure.}

    \label{fig:zlatic_example}
\end{figure}

Each move transfers the minimum observed weight in the network, $w_m$; this guarantees that no negative weights are created during the randomization process. In Figure \ref{fig:zlatic_example}, we illustrate a simple example of the Zlatić weight transfer procedure. In this example, the source edges are $(a,b)$ and $(c,d)$, and the target edges are $(a,c)$ and $(b,d)$. The minimum weight $w_m = 2$ is transferred from the source edges to the target edges, preserving the strength of each node, creating the new edge $(b,d)$.

This algorithm has two major limitations: its transition matrix is not symmetric, and the Markov chain is not ergodic. In their paper, the authors provide an example of a transition matrix generated by their algorithm for a specific degree sequence, which is not symmetric. Nevertheless, the reason for this asymmetry is straightforward. Since the source edges are selected from the edge list, and the number of edges changes during the process, the probability of selecting a given pair of edges may differ between consecutive moves.

Moreover, it can be shown with a simple argument that the Markov chain is not ergodic. Suppose we have a network in which all edge weights are even numbers. In this case, $w_m$ is also an even number. Consequently, all operations involve only additions and subtractions of even numbers, which can only produce other even numbers. Therefore, networks with odd edge weights will never be visited.

Finally, this algorithm suffers from a slow mixing time because, at each move, the minimum weight is either added to or subtracted from the selected edges. If the graph has a large range of edge weights, several moves may be required to significantly increase or decrease the weight of a given edge, resulting in slow exploration of the configuration space and, consequently, a long mixing time.

\subsection{Ansmann-Lehnertz algorithm} \label{sec:ansmann_algorithm}

Ansmann and Lehnertz (AL) proposed a different algorithm in 2011 \cite{ansmann2011constrained} to randomize weighted networks while preserving the strength sequence. This algorithm was designed to work with both integer and real-valued weights. The algorithm can be summarized as follows:

\begin{enumerate}

    \item \textbf{Input.} The algorithm takes as input the adjacency matrix $A$ of the network and the total number of iterations $T$.

    \item \textbf{Select four random nodes.} Select four distinct nodes $a$, $b$, $c$, and $d$ uniformly at random from the network.

    \item \textbf{Choose a random weight to transfer.} Randomly select a real number $w$ uniformly from the interval:
    \begin{equation}
        [-\min(A_{ab}, A_{cd}), \min(A_{bc}, A_{ad})]
        \label{eq:interval}
    \end{equation}

    \item \textbf{Transfer the weight.} Update the weights of the edges as follows:

    \begin{equation}
        \begin{aligned}
            A_{ab}' &= A_{ab} + w, \\
            A_{cd}' &= A_{cd} + w, \\
            A_{bc}' &= A_{bc} - w, \\
            A_{ad}' &= A_{ad} - w.
        \end{aligned}
        \label{eq:ansmann_transfer}
    \end{equation}

    This operation preserves the strength of each node, as the total weight of the edges incident to each node remains unchanged. Since the graph is undirected, its adjacency matrix is symmetric, and therefore all the corresponding entries with inverted indices must also be updated. For example, $A_{ab}' = A_{ba}'$, and so on.

    \item \textbf{Repeat.} The algorithm repeats the above steps for the specified number of iterations $T$.

\end{enumerate}

There are two crucial differences between this algorithm and the one proposed by Zlatić et al. First, the weight $w$ transferred between the edges is not the current minimum weight in the network. Instead, it is chosen from the interval defined in Eq. \ref{eq:interval}, which guarantees that all involved edges remain non-negative. 

The other main difference lies in step 2 of the algorithm. In this case, the algorithm does not select two edges from the edge list. Instead, it selects four random nodes, without requiring them to be connected by edges. As we show in Appendix \ref{app:proof_symmetry}, this choice, together with selecting the weight $w$ from the interval in Eq. \ref{eq:interval}, guarantees that the transition matrix is symmetric. Furthermore, the authors proved that this algorithm generates an ergodic Markov chain.

This algorithm was originally designed to randomize the weights of dense or complete networks, for which it performs well. However, when extended to sparse networks, its efficiency decreases significantly. In fact, although selecting four random nodes helps ensure the symmetry of the transition matrix, selecting them without prior knowledge of whether they are connected introduces a significant inefficiency in terms of mixing time. A non-trivial transfer requires at least one of the two edge pairs ${(a,b),(c,d)}$ or ${(a,d),(b,c)}$ to be present in the network, i.e., both edges in at least one of the two pairs must have non-zero weight. If this condition is not satisfied, the interval in Eq. \ref{eq:interval} reduces to $\{0\}$, and the graph remains in the same state for one additional step.

In a sparse network, the probability of selecting four nodes that satisfy this condition can be very low, leading to a high rejection rate and, consequently, a very slow mixing time. To quantify this effect, let us consider a network with $N$ nodes and density $\rho$, where the density is defined as the ratio between the number of edges in the network and the maximum number of edges that can exist in a network with $N$ nodes. If $|E|$ is the number of links, for a one-mode undirected network, the density is defined as:
\[
\rho = \frac{2|E|}{N(N-1)}
\]
Assuming independence between the existence of distinct edges, if we take four nodes $a$, $b$, $c$, and $d$ uniformly at random, the probability that a link exists between $a$ and $b$ is $\rho$, and the probability that a link exists between $c$ and $d$ is also $\rho$. Therefore, the probability that both links exist simultaneously is $\rho^2$. Similarly, the probability that the links $(a,d)$ and $(b,c)$ exist simultaneously is also $\rho^2$. Hence, the probability $p$ that at least one of the two edge pairs exists, and therefore that a valid weight transfer can be applied, is given by:
\begin{equation}
    p = 1 - (1 - \rho^2)^2 \approx 2\rho^2.
    \label{eq:ansmann_acceptance_prob}
\end{equation}

This means that in a relatively sparse network, for example $\rho = 0.1$, the probability of applying a valid weight transfer is only $p \approx 0.02$: only 2\% of proposed moves are accepted, while in the remaining 98\% of cases the algorithm must stay in the same state for an additional step and select four new nodes.

This computational inefficiency can be addressed by selecting an edge directly from the edge list. However, since new edges can be created and existing ones can be deleted after each move, the set of possible edges changes over time. Consequently, the probability of selecting a given pair of edges in two consecutive moves may change, potentially introducing an asymmetry in the transition matrix. We overcome this problem by implementing WEST with the Metropolis–Hastings algorithm, which ensures the symmetry of the transition matrix.

\section{WEST algorithm} \label{sec:west}
In the context of microcanonical null models, the Curveball algorithm and its generalization to one-mode networks efficiently address the problem of sampling graphs with a fixed degree sequence \cite{strona2014fast, carstens2018unifying}. For weighted bipartite networks, we proposed an algorithm called BiWES (Bipartite Weighted Edge Swap) to randomize weighted bipartite networks, simultaneously preserving the strength and degree sequences of both sets of nodes. The BiWES algorithm can also be readily generalized to one-mode networks. Relaxing the constraint on the degree sequence, we have already analyzed two algorithms that allow the strength sequence to be preserved exactly, and both of them have important limitations. As discussed in Section \ref{sec:ansmann_algorithm}, the AL algorithm can perform unbiased sampling of the space of weighted networks with a given strength sequence. However, it has a major limitation related to its long mixing time, which arises from an inefficient move-selection procedure if it is applied to sparse graphs. In particular, the algorithm randomly selects four nodes without knowing whether the corresponding edges are present in the network, and therefore many attempted moves cannot be applied.

In this respect, the Zlatić algorithm is more efficient, as it selects two edges directly from the edge list. Thus, as long as the endpoints of the two selected edges are four distinct nodes, a valid move can be performed. However, the number of edges may vary from one configuration to another, resulting in an asymmetric transition matrix and, consequently, biased sampling.

In this section, we propose a new algorithm named WEST (Weighted Strength Transfer), which is a revised version of the Zlatić algorithm, but which enforces the symmetry of the transition matrix through the Metropolis–Hastings algorithm. In Section \ref{sec:mixing_time} we show that its mixing time is significantly shorter than that of the AL algorithm, particularly for sparse networks. Finally, in Section \ref{sec:ergodicity} we provide a formal proof that the algorithm is ergodic.

\subsection{Metropolis - Hastings algorithm}
In the context of MCMC, the Metropolis–Hastings (MH) algorithm \cite{hastings1970monte} is a powerful tool for sampling the states of an ergodic Markov chain from a target stationary distribution $\Pi$. The idea is to adjust the entries of the transition matrix $P$, using only local knowledge of the system, in order to obtain the desired stationary distribution. This approach has also been successfully employed in other microcanonical models, such as the one proposed in \cite{gray2019generating}.

In the context of edge-swap algorithms, the target distribution is the uniform distribution. Specifically, if we denote by $\mathcal{G}$ the set of all possible network configurations satisfying the given constraints, the target distribution is given by:
\[
\Pi(G) = \frac{1}{|\mathcal{G}|}, \qquad G \in \mathcal{G}.
\]
Here, we provide a general formulation of the MH algorithm to reach a target distribution $\Pi$. Let us assume that the current state of the Markov chain is $x$. From this state, there exists a set of reachable states $Y = \{y_1, y_2, \ldots\}$ such that each of these states can be reached in a single step ($P_{x,y_k} > 0$). Suppose we wish to move from state $x$ to a state $y \in Y$. To ensure that the Markov chain has $\Pi(G)$ as its stationary distribution, the acceptance probability of moving from state $x$ to state $y$ must be computed as:
\begin{equation}
R_{xy} = \min\left(\frac{\Pi(y)}{\Pi(x)} \frac{P_{yx}}{P_{xy}},  \ 1\right)
\label{eq:MH original}
\end{equation}

When we have to perform a move, we draw a random number $r$ from the interval $\left[0, 1\right]$, and the move will be accepted if $r<R_{xy}$; otherwise, the chain will remain in the same state $x$ for one more step. Since the desired stationary distribution is uniform, Equation \ref{eq:MH original} can be simplified as: 
\begin{equation}
    R_{xy} = \text{min}\left(\frac{P_{yx}}{P_{xy}}, \ 1\right)
    \label{eq:MH correct}
\end{equation}
Using $R_{xy}$ as the acceptance probability for each move, the stationary distribution is forced to be uniform.

\subsection{Algorithm description}

We constructed the WEST algorithm based on the same principle as the Zlatić algorithm: we select two links from the edge list and transfer a weight from the source edges to the target edges, but with two important differences. To ensure that no negative weights are created, Zlatić et al. proposed to transfer the minimum current weight $w_m$. As we already discussed in section \ref{sec:zlatic}, this leads to a non-ergodic algorithm; moreover, transferring the minimum weight can lead to a very slow mixing time. In the WEST algorithm, if the links $(a,b)$ and $(c,d)$ are selected from the edge list, we propose to transfer a random weight $w$ uniformly drawn from the interval $[0, \min(w_{ab}, w_{cd})]$. Moreover, as mentioned above, to correct the asymmetry of the transition matrix, we apply the Metropolis-Hastings algorithm to ensure that the stationary distribution is uniform. The WEST algorithm works as follows:

\begin{enumerate}

    \item \textbf{Input.} The algorithm takes as input the adjacency matrix $A$ of the network, the edge list $E$, and the total number of iterations $T$.

    \item \textbf{Select the source edges.} The algorithm randomly selects two edges, $(a, b)$ and $(c, d)$, from the edge list $E$, which we refer to as the \textit{source edges}. The weights of these edges are denoted by $w_{ab}$ and $w_{cd}$, respectively.

    \item \textbf{Determine the target edges.} To preserve the strength of each node, the endpoints of the two selected edges must be cross-wired. The algorithm therefore chooses uniformly at random between the two possible pairings, $\{(a,c),(b,d)\}$ and $\{(a,d),(b,c)\}$. Without loss of generality, in the following, we denote the selected target edges as $(a,k)$ and $(b,l)$.

    \item \textbf{Choose a random weight to transfer.} Randomly select a real number $w$ uniformly from the interval $[0, \min(w_{ab}, w_{cd})]$.

    \item \textbf{Compute the acceptance probability.} Calculate the Metropolis-Hastings acceptance probability $R$.

        \begin{equation}
            R = \min \left(1, \frac{|E|(|E|-1)\min(w_{ab}, w_{cd})}{|E'|(|E'|-1)\min(w_{ak}+w, w_{bl}+w)}\right)
            \label{eq:metropolis_prob}
        \end{equation}
    We prove in Section \ref{sec:acc_probability} that this acceptance probability ensures a uniform stationary distribution.
    \item \textbf{Accept or reject the move.} Draw a random number $r$ from the interval $\left[0, 1\right]$. If $r < R$, accept the move; otherwise, reject it and leave the graph unchanged.

    \item \textbf{Update the weights of the edges.} Update the adjacency matrix $A$ as follows:

    \begin{equation}
        \begin{aligned}
            A_{ab}' &= A_{ab} - w, \\
            A_{cd}' &= A_{cd} - w, \\
            A_{ak}' &= A_{ak} + w, \\
            A_{bl}' &= A_{bl} + w.
        \end{aligned}
    \end{equation}

    Since the graph is undirected, its adjacency matrix is symmetric, and therefore all the corresponding entries with inverted indices must also be updated. The edge list $E$ is also updated accordingly: if the weight of a source edge becomes zero after the transfer, the edge is removed from the edge list $E$. Conversely, if a target edge did not previously exist in the network, it is added to the edge list $E$.

    \item \textbf{Repeat.} Repeat the above steps for the specified number of iterations $T$.

\end{enumerate}

Figure \ref{fig:west_example} shows an example of a randomization step of the WEST algorithm. In Step 5 of the algorithm, the acceptance probability is given by Eq. \ref{eq:metropolis_prob}. In Section \ref{sec:acc_probability}, we describe its derivation within the Metropolis-Hastings framework.

From a computational perspective, step 7 of the algorithm is critical. In this algorithm, existing edges are extracted from the edge list in step 2. Since the number of edges changes over time, with some edges being created and others removed, the edge list must be updated each iteration accordingly. In most cases, after a move, the number of links either remains unchanged or increases, rather than decreases. This is because removing a link requires the algorithm to randomly draw a weight that exactly matches either $A_{ad}$ or $A_{bc}$. Such an event is unlikely, especially when the network contains a wide range of possible weight values, and has approximately zero probability when weights are continuous. Nevertheless, in the most general case, it may be useful to remove an edge from the edge list as efficiently as possible. If this operation is not implemented using appropriate data structures, removing an edge requires a computational cost of $O(E)$, potentially slowing down the algorithm. In Appendix \ref{app:data_structure}, we discuss two different solutions that allow WEST to achieve a computational cost of $O(1)$ per iteration.

\subsection{Metropolis-Hastings acceptance probability} \label{sec:acc_probability}
To understand why the acceptance probability is calculated as in Equation \ref{eq:metropolis_prob}, we need to compute the transition probabilities $P_{G,G'}$ and $P_{G',G}$, which represent the probabilities of moving from graph $G$ to graph $G'$ and vice versa. Suppose that the algorithm is currently at the state $G$ and selects $(a,b)$ and $(c,d)$ as source edges, $(a,k)$ and $(b,l)$ as target edges, and finally $w$ as the weight to transfer. After applying this move, the algorithm will transition to the state $G'$. The only way to reverse the move and return to graph $G$ is to select the two edges $(a,k)$ and $(b,l)$ as the source edges, the edges $(a,b)$ and $(c,d)$ as the target edges, and the same weight $w$. Therefore, we need to compute the probabilities of selecting the source edges, the target edges, and the weight $w$ in both directions. The transition probability $P_{G,G'}$ can be expressed as:

\begin{figure}[ht]
    \centering
    \includegraphics[width=0.9\textwidth]{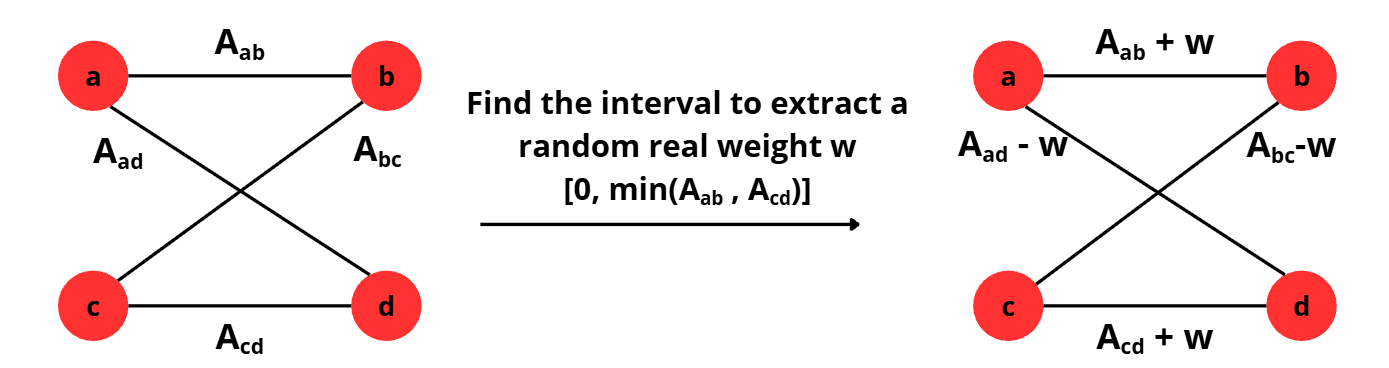}
    \caption{Example of a single step of the WEST algorithm. In this case, the links $(a,b)$ and $(c,d)$ are selected as source edges, while $(a,d)$ and $(b,c)$ are selected as target edges.}
    \label{fig:west_example}
\end{figure}

\begin{equation}
P_{G,G'} = P_{select\_source\_edges} \times P_{select\_target\_edges} \times P_{select\_weight}
\label{eq:p_start}
\end{equation}

The probability of selecting the two source edges is given by:

$$
P_{select\_source\_edges} = \frac{1}{|E|}\frac{1}{(|E|-1)}.
$$

The probability of selecting the target edges is simply $P_{select\_target\_edges} = \frac{1}{2}$, since, as discussed in Step 3, there are two possible pairings of the endpoints of the source edges. Finally, since the weight $w$ is drawn uniformly from the interval $[0, \min(w_{ab}, w_{cd})]$, the probability density of selecting a specific value of $w$ is given by:

$$
P_{select\_weight} = \frac{1}{\min(w_{ab}, w_{cd})}.
$$

Therefore, substituting these probabilities into Equation \ref{eq:p_start}, we obtain the following expression for the transition probability $P_{G,G'}$:

$$
P_{G,G'} =
\frac{1}{2}
\frac{1}{|E|(|E|-1)}
\frac{1}{\min(w_{ab}, w_{cd})}.
$$

Similarly, the transition probability $P_{G',G}$ can be expressed as:

\begin{equation}
P_{G',G} = P_{select\_source\_edges}' \times P_{select\_target\_edges}' \times P_{select\_weight}'
\label{eq:p_back}
\end{equation}

If the move is accepted, the weights of the edges $(a,k)$ and $(b,l)$ become $w_{ak}+w$ and $w_{bl}+w$, respectively. Therefore, the transition probability $P_{G',G}$ can be expressed as:

$$
P_{G',G} =
\frac{1}{2}
\frac{1}{|E'|(|E'|-1)}
\frac{1}{\min(w_{ak}+w, w_{bl}+w)}.
$$

Substituting the expressions for $P_{G,G'}$ and $P_{G',G}$ into Equation \ref{eq:MH correct}, we obtain the acceptance probability $R$ given in Equation \ref{eq:metropolis_prob}.

\subsection{Evaluation of the mixing time} \label{sec:mixing_time}
In the context of MCMC algorithms, the number of iterations required to reach the stationary distribution is referred to as the mixing time. Except in very rare cases, this quantity cannot be determined analytically. In the specific case of microcanonical algorithms, the number of moves required to achieve randomization is typically estimated using heuristic methods. Neal proposed a method to evaluate the mixing time of the Curveball algorithm \cite{neal2025stopping}. This methodology can be readily generalized to weighted networks, and in this section, we use the same framework to compare the mixing times of the WEST and AL algorithms. Here we briefly summarize Neal's method.

Suppose that we have a real-world network described by its adjacency matrix $A^{(0)}$. We generate an ensemble of $V$ identical copies of $A^{(0)}$ and let each copy evolve independently for $t_1$ steps according to the microcanonical randomization algorithm. This procedure produces an ensemble of randomized adjacency matrices

\[
K^{(t_1)} = \left\{A_1^{(t_1)}, A_2^{(t_1)}, \dots, A_V^{(t_1)}\right\}.
\]

For each randomized network, we compute its distance from the original network $A^{(0)}$, obtaining the distance vector

\[
D^{(t_1)} = \left[d_1^{(t_1)}, d_2^{(t_1)}, \dots, d_V^{(t_1)}\right].
\]

To quantify the distance between two adjacency matrices, we use the normalized Manhattan distance, which is the same metric adopted by Neal in his paper.

Starting from the networks in $K^{(t_1)}$, we let each network evolve independently for an additional $t_2$ steps, obtaining a new ensemble of adjacency matrices $K^{(t_2)}$. We then compute the distance of each network in $K^{(t_2)}$ from the original network $A^{(0)}$ using the normalized Manhattan distance, obtaining a new distance vector $D^{(t_2)}$. The underlying idea is that, if the Markov chain has not yet reached its stationary distribution, the distribution of distances from the original network will continue to change as the number of randomization steps increases. Conversely, once the chain has reached stationarity, the distance distribution should no longer exhibit systematic changes with further randomization.

\begin{figure}[ht]
    \centering
    \includegraphics[width=0.48\textwidth]{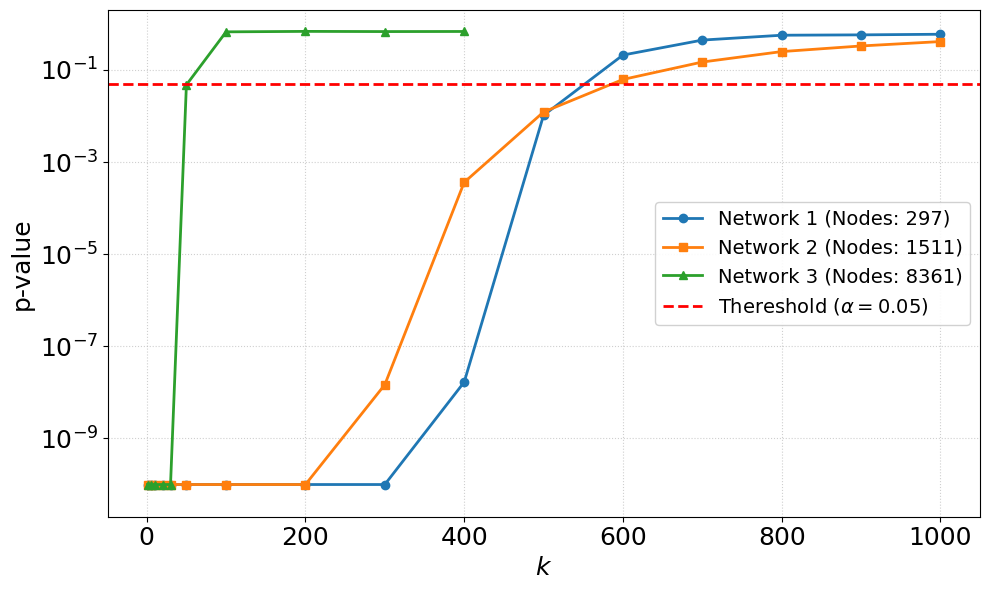}
    \hspace{0.01\textwidth}
    \includegraphics[width=0.48\textwidth]{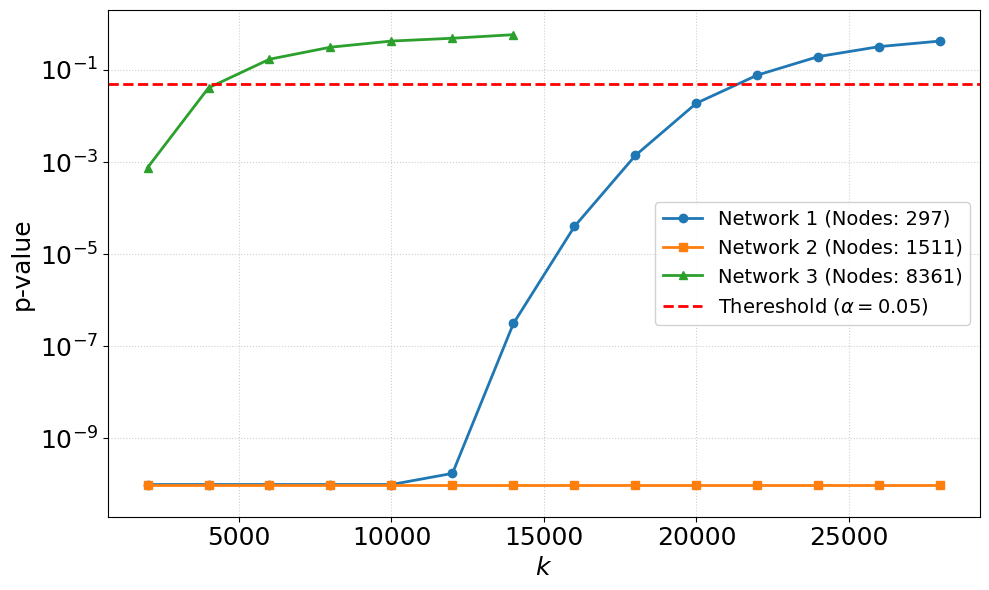}

    \caption{In the left panel, we report the results of Neal's test for the WEST algorithm applied to three real-world networks. In the right panel, we report the results of Neal's test for the AL algorithm applied to the same networks. The $p$-values are computed after $k \times |E|$ iterations of the corresponding algorithm, where $k$ is the parameter shown on the $x$-axis. The horizontal dashed line indicates the significance threshold of $0.05$, above which we consider the stationary distribution to have been reached. For visualization purposes, $p$-values below $10^{-10}$ are set to $10^{-10}$.}
    \label{fig:mixing_time_west}
\end{figure}

Therefore, we iteratively compare the distance distributions $D^{(t_n)}$ and $D^{(t_{n+1})}$ to assess whether they are statistically distinguishable. Specifically, we use the Kolmogorov-Smirnov test, with a significance level of $\alpha = 0.05$. If the resulting p-value is lower than $\alpha$, we reject the null hypothesis that the two distance vectors are sampled from the same distribution and let the chain evolve for another $t$ steps. Conversely, if the p-value is greater than $\alpha$, we consider the stationary distribution to have been reached and stop the process. To obtain a more reliable estimate of the p-value, the Neal test can be repeated multiple times, and the resulting p-values can be averaged. The p-values reported in Figure \ref{fig:mixing_time_west} are averages over 1000 independent runs of the Neal test.

We applied the Neal method to three different real-world networks, all available from \cite{clauset2016icon}. The first is a neural network consisting of approximately 300 nodes (neurons) and their physical connections \cite{watts1998collective}. The second network represents scientific collaborations between institutions in New Zealand and contains approximately 1,500 nodes \cite{aref2018analysing}.  Finally, the third network contains approximately 8,000 nodes and is a co-authorship network, in which two authors are connected if they have co-authored at least one paper \cite{newman2001structure}.

The left panel of Figure \ref{fig:mixing_time_west} shows the results obtained using Neal's method for the WEST algorithm, while the right panel presents the corresponding results for the AL algorithm. Figure \ref{fig:mixing_time_west} shows the p-values obtained from the Kolmogorov-Smirnov test as a function of the parameter $k$. This parameter determines the number of randomization moves performed before computing the p-value, which is equal to $k\times|E|$, where $|E|$ denotes the number of links in the original network.

The results clearly demonstrate that the WEST algorithm achieves significantly shorter mixing times. For the first and third networks, the mixing time of WEST is approximately 36 and 100 times shorter, respectively, than that of the AL algorithm. For the second network, the mixing time of the AL algorithm is so long that the stationary distribution cannot be reached even after $28 \times 10^4 \times |E|$ iterations. These results show that the WEST algorithm is significantly more efficient. Nevertheless, the test indicates that the estimated mixing time of the WeST algorithm can still be relatively large. In fact, for the third network, the significance threshold is reached at $k = 1000$. In Section \ref{sec:pval}, we performed another mixing time evaluation for the practical use of the WEST algorithm for the statistical validation of links. We show that for this practical use, the WEST algorithm has a lower mixing time. 

Finally, it is important to compare the WEST algorithm with the AL algorithm in terms of runtime. Both algorithms can be implemented with a time complexity of $O(1)$ per move, since the operations required to perform a single move do not depend on the size of the network. For sparse networks, the AL algorithm has a slow mixing time because the probability of obtaining a valid move can be extremely low. However, the runtime required to perform a single move is lower than that of WEST. In fact, a randomization step of the AL algorithm only requires selecting four nodes, checking whether the move is valid, drawing a random number, and updating the adjacency matrix using only sums and differences. The WEST algorithm requires essentially the same operations, but also involves floating-point operations to compute the Metropolis-Hastings acceptance probability. Moreover, applying the technique described in Appendix \ref{app:data_structure} to maintain a constant computational cost per iteration results in a small performance overhead.

In particular, using the code available in our GitHub repository \cite{github}, we estimate that, when the two algorithms are run for the same number of randomization steps, the AL algorithm is approximately $1.2$-$1.4$ times faster than WEST. The situation is reversed when considering the number of moves required to reach the stationary distribution. The number of moves required by the AL algorithm is significantly higher than that required by WEST. Therefore, in terms of runtime, WEST is preferable for sparse networks, as almost every proposed move is accepted. For networks with high link density, however, the situation changes. In the limit of a complete graph, each move of the AL algorithm becomes non-trivial, and given its lower computational cost compared to WEST, the AL algorithm becomes the preferable and more efficient choice.

\subsubsection{Mixing time for statistical validation of link} \label{sec:pval}
In our previous work \cite{glaviano2026unbiased}, which introduced another microcanonical method for simultaneously preserving the degree and strength sequences, we showed that, for the practical purpose of statistical link validation, the mixing time estimated using Neal's methodology is conservative. In fact, we found that using a smaller number of randomization steps than that required to reach the estimated mixing time does not significantly affect the results of the statistical analysis, which remain consistent with those obtained after longer randomization runs. In this section, we adopt the same approach to estimate the number of randomization steps required to use the WEST algorithm for statistical link validation.

Assume that $A$ is the adjacency matrix of a real-world network with $n$ nodes. We can formally define the probability matrix $\mathcal{P}^{True}$ as an $n\times n$ matrix, where each entry $P_{ij}^{True}$ represents the probability that the link between nodes $i$ and $j$ has a weight greater or equal to the observed weight $A_{ij}$ under the null hypothesis of preserving the strength of each node.

Using the WEST algorithm, we can estimate the matrix $\mathcal{P}^{True}$ by creating an ensemble of $N$ random graphs, each obtained by applying $K$ iterations of the WEST algorithm. For each sampled graph, we count how many times the following condition is fulfilled:

\[
A_{ij}^{(r)} \geq A_{ij}
\]

where $A^{(r)}_{ij}$ denotes the $(i,j)$-th entry of the $r$-th sampled random adjacency matrix. In this way, we construct a counting matrix $C^K$ and estimate the probability matrix $\mathcal{P}^K$ by dividing the counting matrix by $N$. By repeating this procedure while increasing the number of randomization moves performed on each sampled matrix, we obtain multiple estimates of the matrix $\mathcal{P}^{True}$. We can then compare these estimates to assess whether further increasing the number of randomization moves significantly affects the estimated probability.

\begin{figure}[ht]
    \centering
    \includegraphics[width=0.7\textwidth]{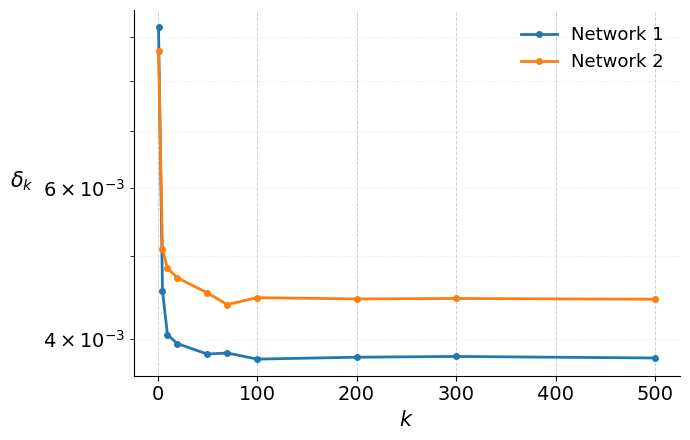}
    \caption{Estimated relative error $\delta_k$ of the probability matrix $\mathcal{P}^k$ with respect to $\mathcal{P}^{700}$ for Networks 1 and 3.
}
    \label{fig:p_val}
\end{figure}

Using Networks 1 and 2, which were also used to evaluate the mixing time using Neal's method in the previous section, we computed different estimates of the matrix $\mathcal{P}^k$ by progressively increasing the number of randomization moves per edge, $k$. Specifically, each random network was sampled after $K = k \times |E|$ moves, where $k$ is an integer in the range $k \in [1,700]$ and $|E|$ is the number of links in the original network. Clearly, the most reliable proxy for the true probability matrix $\mathcal{P}^{True}$ is the one obtained using the largest number of randomization moves per sampled network, as this gives the networks more time to reach the stationary distribution. Neal's test in Figure \ref{fig:mixing_time_west} shows that, for Networks 1 and 2, $600 \times |E|$ moves are sufficient to randomize the network. Therefore, to be conservative, we consider $\mathcal{P}^{\mathrm{True}}$ to be the matrix $\mathcal{P}^{700}$, obtained after applying $700 \times |E|$ moves before sampling a single network. Finally, we compare all the other matrices $\mathcal{P}^k$ with the matrix $\mathcal{P}^{700}$ by computing the average relative error as follows:

\begin{equation}
\delta_k = \frac{1}{|\Omega|} \sum_{(i,j) \in \Omega} \frac{\left| \mathcal{P}_{ij}^k - \mathcal{P}_{ij}^{700} \right|}{\mathcal{P}_{ij}^{700}}
\label{eq:mre}
\end{equation}
where $|\Omega|$ denotes the cardinality of the set $\Omega = \{(i,j): A_{ij}>0 \ \land \ \mathcal{P}_{ij}^{700} > 10^{-5}\}$. We restrict our analysis to probabilities larger than $10^{-5}$, since considering smaller probabilities for a sample size of $N = 10^{7}$ may lead to large relative errors in the probability estimates. Figure \ref{fig:p_val} reports the results for Networks 1 and 3, showing $\delta_k$ as a function of $k$. The results suggest that, although Neal's test indicates a relatively long mixing time, the estimation of the matrix $\mathcal{P}$ is not significantly affected by allowing the Markov chain to evolve for a longer time. Therefore, for the practical purpose of statistical link validation, a mixing time of approximately $30\times|E|$ iterations appears to be sufficient for the two tested networks.

\subsection{WEST produces an ergodic Markov Chain: Proof} \label{sec:ergodicity}
In this section, we provide a formal proof that the WEST algorithm produces an ergodic Markov chain. To prove that a Markov chain is ergodic, it is necessary to show that the chain is both irreducible and aperiodic. Aperiodicity is guaranteed by the presence of self-loops in the Markov chain. Since WEST uses the Metropolis-Hastings algorithm, which assigns a non-zero rejection probability to each move, we can conclude that the Markov chain is aperiodic. Therefore, it is sufficient to prove that the Markov chain is irreducible, meaning that any state can be reached from any other state in a finite number of steps. To prove the irreducibility, we will use the concept of an \textit{alternating cycle} that was already successfully used to prove that the undirected Maslov-Sneppen algorithm is ergodic \cite{lowcay2013constrained}.   

For simplicity, we consider a weighted network with integer-valued weights. The proof is then extended to the case of real-valued weights at the end of this section.

Let us denote by $\mathcal{G}$ the space of all possible weighted networks with a given strength sequence. Consider two arbitrary networks $G_1$ and $G_2$ belonging to $\mathcal{G}$, described by their adjacency matrices $A$ and $B$, respectively. We want to prove that it is possible to reach $B$ from $A$ in a finite number of steps using the weight transfer procedure described in the WEST algorithm. Let us define the difference matrix $D$ as the difference between the two adjacency matrices:

$$
D = B - A.
$$

The entries of $D$ can be positive, negative, or zero. Since both $A$ and $B$ have the same strength sequence, the sum of the entries in each row (or column) of $D$ must be zero. It can be shown as follows:

$$
\sum_j A_{ij} = \sum_j B_{ij} = s_i.
$$

Therefore, the sum of the entries in row $i$ of $D$ is

$$
\sum_j D_{ij}
= \sum_j (B_{ij} - A_{ij})
= \sum_j B_{ij} - \sum_j A_{ij}
= s_i - s_i
= 0.
$$

Since each row of $D$ sums to zero, whenever $A \neq B$, any row containing a nonzero entry must contain at least one positive entry and at least one negative entry. A positive entry $D_{ij}$ indicates that the weight of edge $(i,j)$ in $A$ must be increased to reach its value in $B$, whereas a negative entry indicates that the corresponding edge weight must be decreased.

Let us now define a distance metric between $A$ and $B$:

\begin{equation}
\Delta(A, B) = \sum_{i<j} |A_{ij} - B_{ij}| = \sum_{i<j} |D_{ij}|.
\label{eq:distance}
\end{equation}

If the two networks are identical, then $\Delta(A, B) = 0$. Otherwise, $\Delta(A, B) > 0$. Our goal is therefore to show that, starting from any network $G \in \mathcal{G}$, the weight transfer procedure of the WEST algorithm can always be used to reduce the distance $\Delta(A,B)$ to an eventually zero value, so that the two networks become identical.

\begin{figure}[ht!]
    %\centering
    \input{matrix_proof.tex}
    \caption{In this figure, we illustrate a single step of the proof of the ergodicity of the WEST algorithm. $A$ and $B$ are two adjacency matrices with the same strength sequence. The difference matrix $D = B - A$ is shown in the lower-left panel. We select an alternating cycle involving four nodes, $1$, $2$, $3$, and $4$. Each color in the matrix $D$ represents an edge involved in the alternating cycle. Furthermore, since the matrix is symmetric, we have also highlighted the corresponding symmetric entry, which will be updated as well. The arrows in the matrix indicate the direction of the alternating cycle, which starts with the entry $D_{12}$, which is negative, and continues with the entry $D_{23}$, which is positive, and so on. After detecting the alternating cycle, we can select the edges $(1,2)$ and $(3,4)$ as source edges and the edges $(2,3)$ and $(1,4)$ as target edges. By transferring a weight of $1$ from the source edges to the target edges, the distance is reduced from $\Delta(A,B) = 8$ to $\Delta(A',B) = 6$.}
    \label{fig:matrix_proof}
\end{figure}

Let us assume that the entry $D_{ij}$ is negative. Since the matrix is symmetric, $D_{ji}$ must be negative as well. This implies that there must be at least one positive entry in the row $D_{j}$, let us select the positive entry $D_{jk}$. Using the same argument, we can find a negative entry in the row $D_{k}$, let us denote it as $D_{kl}$. This process can be repeated until we reach the starting node $i$, closing a cycle of positive and negative entries. This cycle is usually referred to as an \textit{alternating cycle}. 
\[
i \xrightarrow{\scriptstyle -} j
\xrightarrow{\scriptstyle +} k
\xrightarrow{\scriptstyle -} l
\xrightarrow{\scriptstyle +} \cdots
\xrightarrow{\scriptstyle +} i
\]

The sign $i \xrightarrow{\scriptstyle -} j$ indicates that the entry $D_{ij}$ is negative, while the sign $j \xrightarrow{\scriptstyle +} k$ indicates that the entry $D_{jk}$ is positive and so on. Let us consider the first four nodes of the alternating cycle, $i$, $j$, $k$, and $l$. We know that to reduce the distance $\Delta(A,B)$, we need to increase the weight of edge $A_{jk}$, and decrease the weight of edges $A_{ij}$ and $A_{kl}$. This can be achieved by selecting the edges $(i,j)$ and $(k,l)$ from the edge list as source edges, selecting $(j,k)$ and $(i,l)$ as target edges, and transferring the minimum possible weight $w = 1$.
\begin{equation}
\begin{aligned}
    A'_{ij} &= A_{ij} - 1, \\
    A'_{kl} &= A_{kl} - 1, \\
    A'_{jk} &= A_{jk} + 1, \\
    A'_{il} &= A_{il} + 1.
\end{aligned}
\label{eq:update}
\end{equation}
The algorithm WEST guarantees that this move is always available because the edges $(i,j)$ and $(k,l)$ have non-zero weights, since they are in the edge list; moreover, it is always possible to choose $w = 1$ as the weight to transfer. We know by construction that the distance $\Delta(A', B)$ is less than $\Delta(A, B)$ by at least 2 units, because:
\begin{enumerate}
    \item Since \(A_{ij} > B_{ij}\), subtracting \(1\) from \(A_{ij}\) reduces the distance by \(1\).

    \item Since \(A_{kl} > B_{kl}\), subtracting \(1\) from \(A_{kl}\) reduces the distance by \(1\).

    \item Since \(A_{jk} < B_{jk}\), adding \(1\) to \(A_{jk}\) reduces the distance by \(1\).

    \item Finally, we must consider the cross-edge \((i,l)\), which receives an additional weight of \(1\). In this case, since we truncated the alternating cycle to 4 nodes, we do not know if this moves the weight closer or further from the target value. Therefore, in the worst-case scenario, the distance may increase by \(1\).
\end{enumerate}

Therefore, summing the four contributions, the distance $\Delta(A', B)$ decreases by 4 units if increasing the weight of link $(i,l)$ brings its weight closer to the target value. In the worst-case scenario, the global distance still decreases by 2 units. 

Since the distance can be decreased by 2 or 4 at each step, both of which are even numbers, we also need to prove that, for two distinct matrices $A$ and $B$ with the same strength sequence, the distance defined by Eq.~\ref{eq:distance} is always even. This follows from the following fundamental algebraic relation:
\[
|x-y|=x+y-2\min(x,y)
\]
Using this equation, we can write the distance between the two matrices in another form:
\begin{align*}
\Delta(A, B) &= \sum_{i<j} |A_{ij} - B_{ij}| = \sum_{i<j} \left[ A_{ij} + B_{ij} - 2\min(A_{ij}, B_{ij}) \right] \\
&= \sum_{i<j} \left[ A_{ij} + B_{ij} - 2\min(A_{ij}, B_{ij}) \right] = \sum_{i<j} A_{ij} + \sum_{i<j} B_{ij} - 2\sum_{i<j} \min(A_{ij}, B_{ij}) 
\end{align*}
Since $A$ and $B$ have the same strength sequence, they have the same total weight $W$, and therefore the sum of the entries above the diagonal is the same for both matrices:
\[
\Delta(A,B) = W + W - 2\sum_{i<j} \min(A_{ij}, B_{ij}) = 2 \left[ W - \sum_{i<j} \min(A_{ij}, B_{ij}) \right]
\]
This proves that $\Delta(A,B)$ is always even. 

To finally prove that the Markov chain is irreducible, we need to show that it is always possible to find an alternating cycle in the difference matrix $D$ of length at least $4$. In other words, we want to show that even if the two matrices are very similar, if they are different, there are always at least four nodes that can be selected to reduce the distance.

It is impossible for a single entry of the matrix $D$ to be non-zero, since the sum of each row must be zero. Therefore, at least two entries in a single row must be non-zero, one positive and one negative. Let us assume that $D_{ij}$ is negative. Since the matrix is symmetric, $D_{ji}$ must also be negative. This implies that there must be at least one positive entry in row $D_j$; let us select the positive entry $D_{jk}$. This argument shows that if $A \neq B$, the difference must involve at least three distinct nodes $i$, $j$, and $k$.

We now demonstrate that these non-zero differences cannot be confined to exactly three nodes. Suppose, by contradiction, that the minimal difference involves only nodes $i$, $j$, and $k$. Since the network is undirected and has no self-loops, the adjacency matrix is symmetric and has zeros on the diagonal. Considering that the difference matrix $D$ is also symmetric and that the sum of each row must be zero, we can write the following system of equations:

\[
\begin{aligned}
D_{ij} + D_{ik} = 0 \\
D_{ij} + D_{jk} = 0 \\
D_{ik} + D_{jk} = 0
\end{aligned}
\]

With a few steps, it is possible to show that the only solution to this system is $D_{ij} = D_{ik} = D_{jk} = 0$, which contradicts our assumption that the matrices are different. This argument demonstrates that if the two matrices are different, there always exists an alternating cycle of length at least $4$, which can be used to reduce the distance $\Delta(A,B)$ by $2$ or $4$ units at each step. Since $\Delta(A,B)$ is always even, by repeating this process, we can eventually reach a configuration where $\Delta(A,B) = 0$, meaning that the two networks are identical. This proves that the Markov chain is irreducible. Since we already know that the Markov chain is aperiodic, we can conclude that it is ergodic. 

This proof of ergodicity can be readily extended to networks with real-valued weights. For integer weights, we showed that transferring a weight of $1$, the smallest possible positive integer weight, is sufficient to reduce the distance $\Delta(A,B)$. The same argument can be extended to real-valued weights by transferring a weight of $\epsilon$, where $\epsilon$ is the smallest positive value representable at the chosen numerical precision. In this case, the distance $\Delta(A,B)$ is reduced by at least $2\epsilon$ at each step, and the same argument can be used to show that the Markov chain is irreducible and, consequently, ergodic.

\section{Conclusions}
In this work, we present WEST (Weighted Strength Transfer), a new microcanonical algorithm to randomize a weighted network with integer- or real-valued weights while preserving the strength sequence of the original network. We propose this algorithm as a microcanonical alternative to the canonical WCM and BiWCM. The same problem was addressed by two algorithms proposed by Zlatić et al. in 2009 \cite{zlatic2009rich} and Ansmann and Lehnertz in 2011 \cite{ansmann2011constrained}. In Section \ref{sec:zlatic}, we prove that the algorithm proposed by Zlatić is not ergodic and does not have a symmetric transition matrix. These two shortcomings make the algorithm unreliable for generating uniformly sampled graphs with a fixed strength sequence.

The algorithm proposed by Ansmann and Lehnertz, instead, is ergodic and has a symmetric transition matrix, making it theoretically suitable for generating unbiased samples of graphs. This algorithm was designed to randomize the weights of complete graphs, for which it performs particularly well. Nevertheless, as discussed in Section \ref{sec:ansmann_algorithm}, when applied to relatively sparse graphs, the algorithm's design results in a high rejection rate of proposed moves during the randomization process. In Section \ref{sec:mixing_time}, we show that this aspect of the algorithm results in a prohibitive mixing time, making it unreliable, especially for sparse graphs.

The WEST algorithm has a design similar to that proposed by Zlatić, but it resolves the problem of asymmetry by using the Metropolis-Hastings algorithm to enforce a uniform stationary distribution. In Section \ref{sec:ergodicity}, we mathematically prove that the WEST algorithm is ergodic and can therefore explore the entire configuration space of graphs with a fixed strength sequence. Finally, in Section \ref{sec:mixing_time}, we show that its mixing time is not prohibitive for randomizing small- to medium-sized networks. Considering these properties, WEST currently represents the most reliable microcanonical algorithm for randomizing weighted networks while preserving the strength sequence. We provided a Python implementation of the algorithm on GitHub \cite{github}.

WEST algorithm randomizes a network, preserving the strength of each node, along with BiWES \cite{glaviano2026unbiased}, which preserves the strength and the degree simultaneously, may represent an alternative with respect to canonical model that fixes the same constraint on average. In future work, we will test these algorithms as null models to study real-world networks, comparing microcanonical and canonical models in the context of weighted networks.

\section*{ACKNOWLEDGMENTS}
G.G. acknowledges financial support in this work by the European Union Next Generation EU through the project GRINS (Growing Resilient, Inclusive and Sustainable), funded within the framework of the Piano Nazionale di Ripresa e Resilienza (PNRR), Mission 4 ‘Istruzione e Ricerca’, Component 2 ‘Dalla Ricerca all'Impresa’, Investment 1.3 (PE0000018).

\appendix
\include{appendix1}
\include{appendix2}

\newpage
\bibliographystyle{unsrt} 
\bibliography{bibliography}
\end{document}

%% file: matrix_proof.tex
    \begin{tikzpicture}[
        % Stili per le celle
        cell/.style={rectangle, draw, minimum size=0.9cm, font=\large},
        % Colori per le 4 coppie del ciclo alternato
        c1/.style={fill=red!20},      % Coppia (1,2) e (2,1)
        c2/.style={fill=blue!20},     % Coppia (2,3) e (3,2)
        c3/.style={fill=green!20},    % Coppia (3,4) e (4,3)
        c4/.style={fill=orange!30},   % Coppia (1,4) e (4,1)
        >=Stealth
    ]

    % ==========================================
    % RIGA SUPERIORE: MATRICI A e B
    % ==========================================

    % Matrice A (Current)
    \matrix (A) [matrix of math nodes,
                 nodes={cell, anchor=center},
                 column sep=-\pgflinewidth, row sep=-\pgflinewidth] {
      0 &  2 & 1 &  1 & 0 \\
      2 & 0 &  1 & 2 & 3 \\
      1 &  1 & 0 &  2 & 2 \\
      1 & 2 &  2 & 0 & 1 \\
      0 & 3 & 2 & 1 & 0 \\
    };
    \node[above=0.2cm of A] {\textbf{Matrix} $A$ (Current Network)};
    
    % Etichette A
    \foreach \i in {1,...,5} {
        \node[above, font=\small\bfseries, text=gray] at (A-1-\i.north) {\i};
        \node[left, font=\small\bfseries, text=gray] at (A-\i-1.west) {\i};
    }

    % Matrice B (Target)
    \matrix (B) [matrix of math nodes, right=4.6cm of A,
                 nodes={cell, anchor=center},
                 column sep=-\pgflinewidth, row sep=-\pgflinewidth] {
      0 & 1 & 1 & 1 & 1 \\
      1 & 0 & 3 & 2 & 2 \\
      1 &  3 & 0 & 1 & 1 \\
      1 & 2 & 1 & 0 & 2 \\
      1 & 2 & 1 & 2 & 0 \\
    };
    \node[above=0.2cm of B] {\textbf{Matrix} $B$ (Target Network)};

    % Etichette B
    \foreach \i in {1,...,5} {
        \node[above, font=\small\bfseries, text=gray] at (B-1-\i.north) {\i};
        \node[left, font=\small\bfseries, text=gray] at (B-\i-1.west) {\i};
    }

    % ==========================================
    % RIGA INFERIORE: MATRICI D e D'
    % ==========================================

    % Matrice D = B - A
    \matrix (D) [matrix of math nodes, below=2cm of A,
                 nodes={cell, anchor=center},
                 column sep=-\pgflinewidth, row sep=-\pgflinewidth] {
      0 & |[c1]| -1 & 0 & |[c4]| 0 & 1 \\
      |[c1]| -1 & 0 & |[c2]| +2 & 0 & -1 \\
      0 & |[c2]| +2 & 0 & |[c3]| -1 & -1 \\
      |[c4]| 0 & 0 & |[c3]| -1 & 0 & +1 \\
      1 & -1 & -1 & 1 & 0 \\
    };
    \node[above=0.2cm of D] {\textbf{Difference Matrix} $D = B - A$};
    \node[below=0.2cm of D, align=center, font=\small] {
        Global Distance: $\Delta(A,B) = \sum_{i<j} |D_{ij}| = \mathbf{8}$ \\
        Alternating Cycle: $1 \xrightarrow{-} 2 \xrightarrow{+} 3 \xrightarrow{-} 4$
    };

    % Etichette D
    \foreach \i in {1,...,5} {
        \node[above, font=\small\bfseries, text=gray] at (D-1-\i.north) {\i};
        \node[left, font=\small\bfseries, text=gray] at (D-\i-1.west) {\i};
    }

    % Frecce per mostrare il ciclo alternato in D
    \draw[->, very thick, black!80, shorten >=12pt, shorten <=12pt] 
        (D-1-2.center) -- (D-2-3.center);
    \draw[->, very thick, black!80, shorten >=12pt, shorten <=12pt] 
        (D-2-3.center) -- (D-3-4.center);
    \draw[->, very thick, black!80, shorten >=12pt, shorten <=12pt] 
        (D-3-4.center) -- (D-1-4.center);
    %\draw[->, very thick, black!80, shorten >=12pt, shorten <=12pt] 
        %(D-1-4.center) -- (D-1-2.center);

    % Matrice D' (Aggiornata)
    \matrix (Dp) [matrix of math nodes, below=2cm of B,
                  nodes={cell, anchor=center},
                  column sep=-\pgflinewidth, row sep=-\pgflinewidth] {
      0 & |[c1]| 0 & 0 & |[c4]| -1 & 1 \\
      |[c1]| 0 & 0 & |[c2]| +1 & 0 & -1 \\
      0 & |[c2]| +1 & 0 & |[c3]| 0 & -1 \\
      |[c4]| -1 & 0 & |[c3]| 0 & 0 & +1 \\
      1 & -1 & -1 & 1 & 0 \\
    };
    \node[above=0.2cm of Dp] {\textbf{Updated Matrix} $D'$};
    \node[below=0.2cm of Dp, align=center, font=\small] {
        Global Distance: $\Delta(A',B) = \sum_{i<j} |D'_{ij}| = \mathbf{6}$ \\
        
    };

    % Etichette D'
    \foreach \i in {1,...,5} {
        \node[above, font=\small\bfseries, text=gray] at (Dp-1-\i.north) {\i};
        \node[left, font=\small\bfseries, text=gray] at (Dp-\i-1.west) {\i};
    }

    % ==========================================
    % FRECCE DI COLLEGAMENTO GLOBALI
    % ==========================================

% Freccia per la mossa WeST da D a D'
\draw[->, ultra thick, shorten >=15pt, shorten <=5pt] 
    ([yshift=70pt]D.east) -- 
    node[
        above,
        align=center,
        font=\small
    ] {
        \textbf{WeST Update}\\
        ($w=1$)
    } 
    node[
        below,
        align=center,
        font=\footnotesize
    ] {
        Source edges: $(1,2)$, $(3,4)$\\
        Target edges: $(2,3)$, $(1,4)$\\[3pt]
        $\begin{gathered}
            A'_{1,2} = A_{1,2} - 1 \\
            A'_{3,4} = A_{3,4} - 1 \\
            A'_{2,3} = A_{2,3} + 1 \\
            A'_{1,4} = A_{1,4} + 1
        \end{gathered}$\\[3pt]
        \begin{minipage}{4cm}
            \centering
            The symmetric entries are updated accordingly.
        \end{minipage}
    } ([yshift=70pt]Dp.west);
    \end{tikzpicture}
    
  

%% file: appendix1.tex
\section{Ansmann - Lehnertz algorithm produces a transition matrix: proof} \label{app:proof_symmetry}
Let us consider a graph $G$, described by its adjacency matrix $A$, and a graph $G'$, described by its adjacency matrix $A'$, which is obtained from $A$ by applying the weight-transfer procedure after selecting the four nodes $a$, $b$, $c$, and $d$ and transferring a weight $w$. To return to the previous configuration from $G'$, it is necessary to select the same four nodes $a$, $b$, $c$, and $d$ and transfer a weight $-w$. Since the number of nodes does not change during the randomization process, the probability of selecting the same four nodes is the same in both directions. Therefore, it is only necessary to show that the probability density $P_{G,G'}$ of choosing the real number $w$ is equal to the probability density $P_{G',G}$ of transferring $-w$, once the same four nodes have been selected in state $G'$. In this case, it is more appropriate to talk about a probability density, since $w$ is a continuous random variable drawn from a uniform distribution. As described in the algorithm, the weight $w$ is drawn uniformly from the interval

\[
[-\min(A_{ab}, A_{cd}), \min(A_{bc}, A_{ad})].
\]

The probability density of drawing a value $w$ depends on the length of the interval. Therefore, if we denote the lower bound of the interval by $L=-\min(A_{ab}, A_{cd})$ and the upper bound by $U=\min(A_{bc}, A_{ad})$, the probability density is given by

\[
P_{G,G'} = \frac{1}{U-L}.
\]

After applying the weight-transfer procedure described by Equation \ref{eq:ansmann_transfer}, we need to draw a weight $-w$ to return to the previous configuration. The new interval from which $-w$ can be drawn is given by

\[
[-\min(A_{ab}+w, A_{cd}+w), \min(A_{bc}-w, A_{ad}-w)].
\]

In this case, we denote the lower bound of the interval by

\[
L'=-\min(A_{ab}+w, A_{cd}+w)=L-w,
\]

and the upper bound by

\[
U'=\min(A_{bc}-w, A_{ad}-w)=U-w.
\]

The probability density of drawing the value $-w$ is therefore given by

\[
P_{G',G}
=
\frac{1}{U'-L'}
=
\frac{1}{(U-w)-(L-w)}
=
\frac{1}{U-L}
=
P_{G,G'}.
\]

This proves that the transition matrix is symmetric.

%% file: appendix2.tex
\section{Data structure for a fast edge list update} \label{app:data_structure}
From a computational perspective, the WeST algorithm can be implemented with a time complexity of $O(1)$ per iteration. However, Step 7 requires particular attention, as it involves updating the edge list $E$. Adding and removing edges can become a computational bottleneck if the edge list is updated in a naive manner. In general, removing an element from a list requires $O(N)$ computational time, where $N$ is the number of elements. 

To overcome this limitation, we propose two different solutions, both based on the \textit{swap-and-pop} technique. In the first solution, the edge list can be implemented as a dynamic array, such as a Python list. A dynamic array allows elements to be appended in \(O(1)\) amortized time, while removing an element by value generally requires first finding its position, which takes \(O(|E|)\) time. However, in the WeST algorithm, the edge to be removed is one of the source edges that has just been selected, and therefore its index in the edge list is already known. Consequently, the edge can be removed in \(O(1)\) time by swapping it with the last edge in the list and then removing the last element. This operation is commonly referred to as \textit{swap-and-pop}.

The second solution is conceptually similar to the first one, but it can be more efficient in high-performance environments, such as Just-In-Time (JIT) compilation with the Python package Numba \cite{lam2015numba} or in C++. The main drawback is that it requires more memory. In this approach, the edge list is implemented as a static array with size \(\frac{N(N-1)}{2}\), corresponding to the maximum number of edges in a simple undirected network of \(N\) nodes without self-loops. If the network contains \(|E|\) edges, the first \(|E|\) positions of the array contain the edges present in the network, while the remaining positions are unused. Adding an edge can therefore be performed in \(O(1)\) time by placing it in the edge list at position \(|E|+1\), incrementing by one a counter that tracks the number of edges in the network. Similarly, removing an edge can be performed in \(O(1)\) time by swapping it with the last edge currently stored in the array and then decrementing the edge counter by one. This approach therefore allows efficient edge insertion and removal while avoiding dynamic memory allocation and maintaining a fixed-size array.

%% file: bibliography.bib
@article{maslov2002specificity,
  title={Specificity and stability in topology of protein networks},
  author={Maslov, Sergei and Sneppen, Kim},
  journal={Science},
  volume={296},
  number={5569},
  pages={910--913},
  year={2002},
  publisher={American Association for the Advancement of Science}
}

@article{maslov2004detection,
  title={Detection of topological patterns in complex networks: correlation profile of the internet},
  author={Maslov, Sergei and Sneppen, Kim and Zaliznyak, Alexei},
  journal={Physica A: Statistical Mechanics and its Applications},
  volume={333},
  pages={529--540},
  year={2004},
  publisher={Elsevier}
}

@article{strona2014fast,
  title={A fast and unbiased procedure to randomize ecological binary matrices with fixed row and column totals},
  author={Strona, Giovanni and Nappo, Domenico and Boccacci, Francesco and Fattorini, Simone and San-Miguel-Ayanz, Jesus},
  journal={Nature communications},
  volume={5},
  number={1},
  pages={4114},
  year={2014},
  publisher={Nature Publishing Group UK London}
}

@article{godard2022fastball,
  title={fastball: A fast algorithm to randomly sample bipartite graphs with fixed degree sequences},
  author={Godard, Karl and Neal, Zachary P},
  journal={Journal of Complex Networks},
  volume={10},
  number={6},
  pages={cnac049},
  year={2022},
  publisher={Oxford University Press}
}

@article{carstens2018unifying,
  title={A unifying framework for fast randomization of ecological networks with fixed (node) degrees},
  author={Carstens, Corrie Jacobien and Berger, Annabell and Strona, Giovanni},
  journal={MethodsX},
  volume={5},
  pages={773--780},
  year={2018},
  publisher={Elsevier}
}

@article{park2004statistical,
  title={Statistical mechanics of networks},
  author={Park, Juyong and Newman, Mark EJ},
  journal={Physical Review E—Statistical, Nonlinear, and Soft Matter Physics},
  volume={70},
  number={6},
  pages={066117},
  year={2004},
  publisher={APS}
}

@article{cimini2019statistical,
  title={The statistical physics of real-world networks},
  author={Cimini, Giulio and Squartini, Tiziano and Saracco, Fabio and Garlaschelli, Diego and Gabrielli, Andrea and Caldarelli, Guido},
  journal={Nature Reviews Physics},
  volume={1},
  number={1},
  pages={58--71},
  year={2019},
  publisher={Nature Publishing Group UK London}
}

@article{squartini2011analytical,
  title={Analytical maximum-likelihood method to detect patterns in real networks},
  author={Squartini, Tiziano and Garlaschelli, Diego},
  journal={New Journal of Physics},
  volume={13},
  number={8},
  pages={083001},
  year={2011}
}

@article{zlatic2009rich,
  title={On the rich-club effect in dense and weighted networks},
  author={Zlatic, Vinko and Bianconi, Ginestra and D{\'\i}az-Guilera, Albert and Garlaschelli, Diego and Rao, Francesco and Caldarelli, Guido},
  journal={The European Physical Journal B},
  volume={67},
  number={3},
  pages={271--275},
  year={2009},
  publisher={Springer}
}

@article{ansmann2011constrained,
  title={Constrained randomization of weighted networks},
  author={Ansmann, Gerrit and Lehnertz, Klaus},
  journal={Physical Review E—Statistical, Nonlinear, and Soft Matter Physics},
  volume={84},
  number={2},
  pages={026103},
  year={2011},
  publisher={APS}
}

@article{glaviano2026unbiased,
  title={Unbiased randomization of weighted bipartite networks with exact degree and strength sequences},
  author={Glaviano, G and Miccich{\`e}, S},
  journal={Physical Review E},
  volume={114},
  number={1},
  pages={014312},
  year={2026},
  publisher={APS}
}

@article{mastrandrea2014enhanced,
  title={Enhanced reconstruction of weighted networks from strengths and degrees},
  author={Mastrandrea, Rossana and Squartini, Tiziano and Fagiolo, Giorgio and Garlaschelli, Diego},
  journal={New Journal of Physics},
  volume={16},
  number={4},
  pages={043022},
  year={2014},
  publisher={IOP Publishing}
}

@article{neal2025stopping,
  title={A stopping rule for randomly sampling bipartite networks with fixed degree sequences},
  author={Neal, Zachary P},
  journal={Social Networks},
  volume={80},
  pages={59--64},
  year={2025},
  publisher={Elsevier}
}

@article{carstens2017switching,
  title={Switching edges to randomize networks: what goes wrong and how to fix it},
  author={Carstens, Corrie J and Horadam, Kathy J},
  journal={Journal of Complex Networks},
  volume={5},
  number={3},
  pages={337--351},
  year={2017},
  publisher={Oxford University Press}
}

@article{gray2019generating,
  title={Generating connected random graphs},
  author={Gray, Caitlin and Mitchell, Lewis and Roughan, Matthew},
  journal={Journal of Complex Networks},
  volume={7},
  number={6},
  pages={896--912},
  year={2019},
  publisher={Oxford University Press}
}

@article{hastings1970monte,
    author = {Hastings, W. K.},
    title = {Monte Carlo sampling methods using Markov chains and their applications},
    journal = {Biometrika},
    volume = {57},
    number = {1},
    pages = {97-109},
    year = {1970},
    month = {04},
    issn = {0006-3444},
    doi = {10.1093/biomet/57.1.97},
    url = {https://doi.org/10.1093/biomet/57.1.97},
    eprint = {https://academic.oup.com/biomet/article-pdf/57/1/97/23940249/57-1-97.pdf},
}

@inproceedings{lam2015numba,
  title={Numba: A llvm-based python jit compiler},
  author={Lam, Siu Kwan and Pitrou, Antoine and Seibert, Stanley},
  booktitle={Proceedings of the Second Workshop on the LLVM Compiler Infrastructure in HPC},
  pages={1--6},
  year={2015}
}

@misc{clauset2016icon,
  author       = {Clauset, Aaron and Tucker, Ellen and Sainz, Matthias},
  title        = {The Colorado Index of Complex Networks},
  year         = {2016},
  howpublished = {\url{https://icon.colorado.edu/}},
  note         = {Accessed: 2026-09-10}
}

@article{watts1998collective,
  title={Collective dynamics of ‘small-world’networks},
  author={Watts, Duncan J and Strogatz, Steven H},
  journal={nature},
  volume={393},
  number={6684},
  pages={440--442},
  year={1998},
  publisher={Nature Publishing Group UK London}
}

@inproceedings{aref2018analysing,
  title={Analysing scientific collaborations of New Zealand institutions using Scopus bibliometric data},
  author={Aref, Samin and Friggens, David and Hendy, Shaun},
  booktitle={Proceedings of the Australasian Computer Science Week Multiconference},
  pages={1--10},
  year={2018}
}

@article{newman2001structure,
  title={The structure of scientific collaboration networks},
  author={Newman, Mark EJ},
  journal={Proceedings of the national academy of sciences},
  volume={98},
  number={2},
  pages={404--409},
  year={2001},
  publisher={The National Academy of Sciences}
}

@inproceedings{lowcay2013constrained,
  title={Constrained switching in graphs: a constructive proof},
  author={Lowcay, Callum and Marsland, Stephen and McCartin, Catherine},
  booktitle={2013 International Conference on Signal-Image Technology \& Internet-Based Systems},
  pages={599--604},
  year={2013},
  organization={IEEE}
}

@misc{github,
  author       = {Glaviano, Giuseppe Gabriele},
  title        = {Python implementation of WeST algorithm},
  year         = {2026},
  howpublished = {\url{https://github.com/Glaviano/west}},
  note         = {Accessed: 2026-10-1}
}

@article{bruno2023inferring,
  title={Inferring comparative advantage via entropy maximization},
  author={Bruno, Matteo and Mazzilli, Dario and Patelli, Aurelio and Squartini, Tiziano and Saracco, Fabio},
  journal={Journal of Physics: Complexity},
  volume={4},
  number={4},
  pages={045011},
  year={2023},
  publisher={IOP Publishing}
}
